\documentclass[conference]{IEEEtran}
\IEEEoverridecommandlockouts
\usepackage[T1]{fontenc}
\usepackage{cite}
\usepackage{amsmath,amssymb,amsfonts}
\usepackage{graphicx}
\usepackage{textcomp}
\usepackage{xcolor}

\begin{document}

\title{Geo-Scenic Affect Coding: A Music Recommendation Method That Estimates the Atmosphere of a Scene from Location and Time}

\author{\IEEEauthorblockN{Riku Hayashi}
\IEEEauthorblockA{\textit{Faculty of Data Science} \\
\textit{Musashino University}\\
Tokyo, Japan}
\and
\IEEEauthorblockN{Asako Uraki}
\IEEEauthorblockA{\textit{Faculty of Data Science} \\
\textit{Musashino University}\\
Tokyo, Japan}
\and
\IEEEauthorblockN{Yusuke Takahashi}
\IEEEauthorblockA{\textit{Faculty of Data Science} \\
\textit{Musashino University}\\
Tokyo, Japan}
}

\maketitle

\begin{abstract}
People sense the atmosphere of a time and place from its landscape, weather, time of day, and season and imagine music that fits it. However, current maps mostly hold static attributes, making it difficult to quantify the dynamically changing atmosphere and link it to music. We propose Geo-Scenic Affect Coding, a music recommendation method that estimates the atmosphere of a scene from location and time alone through five maps: 1) constructing a scene of landscape, weather, time of day, and season from a landscape map and weather data; 2) placing the scene on the pleasure--arousal plane based on the affective quality of places; 3) computing the strengths of Hevner's eight adjective clusters placed on the same plane; 4) generating a target point in a space of Hevner's musical elements; and 5) selecting the song closest to the target point among songs represented by audio-extracted musical elements. In a 12-participant evaluation, songs selected by the method were judged to fit more often than those from the reversed scene direction (61\% vs.\ 29\%), indicating that the estimated direction agrees with human judgments, whereas the difference from random selection (51\%) was not significant; improving song selection remains future work.
\end{abstract}


\section{Introduction}\label{sec:intro}

\subsection{Background and Problems}\label{ssec:bg}
The song one wants to hear depends on whether one wishes to match the situation, match one's mood, or move toward a desired mood. Much of the variation in music selection arises from differences in situation, but how strongly the situation influences selection differs among individuals\cite{greb2019}, so there is no single correct recommendation. This study therefore aims to recommend music that fits the situation observable from outside, that is, the scene.

Some methods link scenes and music through emotion using images as input\cite{zhao2020}, and our previous work\cite{hmr2026} also recommended music from in-vehicle camera images while driving. However, occupying the camera at run time degrades the user experience. Location and time are cues for capturing a scene without images, yet current maps are mostly built as static attribute information. Studies that estimate human impressions from street-view images and map them\cite{dubey2016} also provide evaluations fixed at the time of capture, and it remains difficult to quantify the atmosphere of an environment that changes dynamically, such as with weather and time of day.

Linking the quantified atmosphere to music poses a further problem. The accuracy of music emotion recognition (MER) varies greatly among studies, and when a model is applied to a dataset different from its training data, the coefficient of determination can even become negative\cite{ching2025}. Hence, no framework has yet been established that quantifies the atmosphere of a scene from location and time alone and links it to measurable characteristics of music.

\subsection{Matching Scenes and Music}\label{ssec:match}
In this paper, we propose Geo-Scenic Affect Coding, a music recommendation method that estimates the atmosphere of a scene from location and time and outputs a matching song. The scope is restricted by a closed-world assumption: the input is location and time, and the meaning handled is affect (kansei).

We consider that the affective space representing landscapes and that representing music are distinct, and that humans unconsciously translate between them. The affect of landscapes is represented by eight words arranged in a circumplex on the two dimensions of pleasure--displeasure and arousal\cite{russell1980}, while the affect of music is represented by a circle of eight adjective clusters and by musical elements such as tempo and mode\cite{hevner1936}. Since both are arranged along pleasure and arousal, they can be linked by placing them on the same plane using valence and arousal ratings of words\cite{warriner2013}. A study linked places and music through emotion tags\cite{braunhofer2013}, but it depends on manually assigned tags and does not handle changes due to weather or time of day.

In our method, a scene constructed from a landscape map and weather data is represented as a point on the pleasure--arousal plane, and a target point is generated in a space of Hevner's musical elements via the strengths of Hevner's eight clusters. Songs are represented by musical elements extracted from audio and selected by their distance to the target point, without MER. A dynamic scene can be treated as a sequence of single scenes, and the target point is not intended to steer the user toward a desired mood.

\subsection{Contributions}\label{ssec:contrib}
The contributions of this study are the following four.
\begin{itemize}
\item \textbf{Quantifying scenes from location and time alone}: the atmosphere of a scene is quantified as a point on the pleasure--arousal plane without run-time images.
\item \textbf{Linking the affect of landscapes and music}: established vocabularies of each field\cite{russell1980,hevner1936} are placed on the same plane based on word rating data.
\item \textbf{Representing songs by measurable musical elements}: songs are selected by their distance to a target point without dataset-dependent emotion estimation.
\item \textbf{Feasibility study}: an experimental system is built and evaluated with participants.
\end{itemize}

\subsection{Related Work and Positioning}\label{ssec:related}
For situation-aware music recommendation, besides the study using emotion tags mentioned in Section~\ref{ssec:match}\cite{braunhofer2013}, a study recorded heart rate and the pleasure and arousal at listening time together with weather, location, and time, and showed that situational information improves recommendation accuracy\cite{situnes2024}. However, these approaches rely on manual tags, physiological sensors, or user responses. The limitation of static maps noted in Section~\ref{ssec:bg} is also supported by a report that human impressions of the same street change significantly with weather and time of day\cite{harada2025}. On the music side, Hevner\cite{hevner1936} experimentally showed the correspondence between the eight adjective clusters and musical elements. Our previous studies have also analyzed the kansei of music: a kansei metadata generation method for music data dealing with dramatic interpretation\cite{ijichi2005}, and a time-axis granularity synthesizer on semantic data scope, which was applied to music\cite{uraki2026}. These studies analyze the kansei of music itself, and to the best of our knowledge, no study has placed Hevner's clusters on the pleasure--arousal plane and linked them to the affect of landscapes. In contrast, this study uses only location and time, defines the scene--music correspondence on a common plane without tags or training data, and represents songs by measurable musical elements.

Sections~\ref{sec:method}--\ref{sec:discussion} present the method, its implementation, the evaluation, and the discussion and conclusion.

\section{Proposed Method: Geo-Scenic Affect Coding}\label{sec:method}
In this section, we formulate Geo-Scenic Affect Coding as a mathematical model consisting of five maps.

\subsection{Overview}\label{ssec:overview}
\begin{figure}[t]
\centering
\includegraphics[width=0.72\columnwidth]{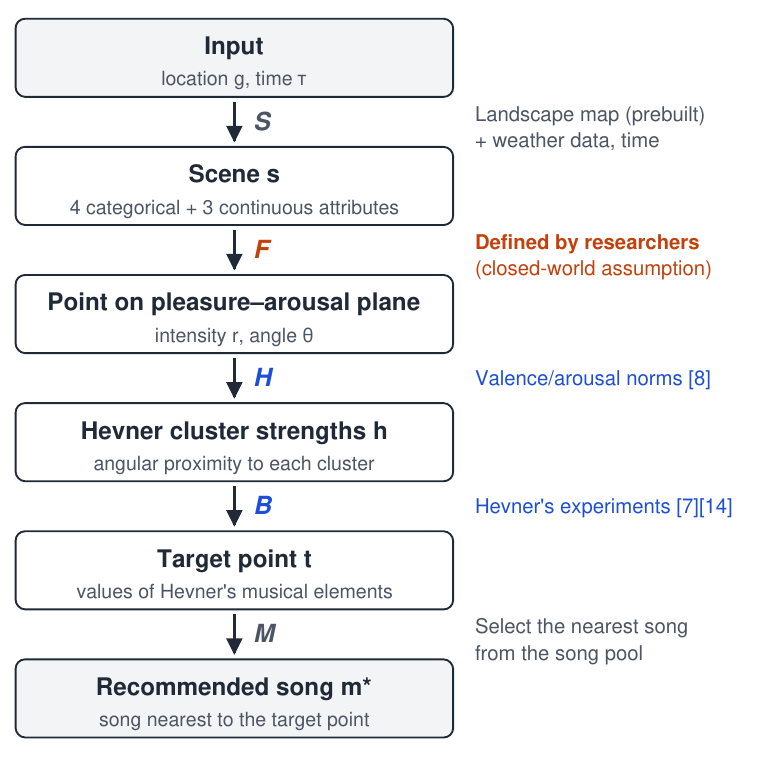}
\caption{Overview of Geo-Scenic Affect Coding. Each stage corresponds to a map in \eqref{eq:chain}; the basis of each map is shown on the right.}
\label{fig:overview}
\end{figure}

Fig.~\ref{fig:overview} shows the overview of the proposed method, Geo-Scenic Affect Coding. The method is defined as a map $\varphi$ that takes a location $g$ and a time $\tau$ as input and outputs a song $m^*$, given by the following composition of maps:
\begin{equation}
\varphi(g, \tau) = (M \circ B \circ H \circ F \circ S)(g, \tau) = m^*.
\label{eq:chain}
\end{equation}
Here, $S$ constructs a scene $s$ from location and time; $F$ maps the scene to a point $(P, A)$ on the pleasure--arousal plane; $H$ maps the point to the pair of the strengths $\boldsymbol{h}$ of Hevner's eight adjective clusters and the scene intensity $r$; $B$ maps them to a target point $\boldsymbol{t}$ in the musical element space; and $M$ selects from the song pool the song $m^*$ closest to the target point. Under the closed-world assumption, $F$ is defined by the researchers, whereas $H$ and $B$ are constructed from existing rating data\cite{warriner2013} and Hevner's experimental results\cite{hevner1936,hevner1937}.

\subsection{Map $S$: Scene Construction (Scene Constructor)}\label{ssec:scene}
We define a scene $s$ that consists of four categorical attributes---landscape, weather, time of day, and season---and three continuous values: naturalness, openness, and liveliness. The landscape and the continuous values are obtained by looking up a prebuilt landscape map at location $g$. The weather is obtained from weather data at time $\tau$, and the time of day and season are determined from $\tau$. The map is prebuilt, so no images or sensors are required at run time.

\subsection{Map $F$: Scene Placement (Atmosphere Quantifier)}\label{ssec:plane}
The map $F$ places the scene at a point $(P, A)$ on the pleasure--arousal plane of the affective quality of places\cite{russell1980}. $F$ consists of the basic contribution of each categorical attribute to pleasure and arousal and of interactions between attributes (e.g., at night the landscape is less visible, so its effect weakens). The continuous values are added as deviations from the mean of the same landscape class to avoid double counting with the basic contribution of the landscape. The resulting point is represented by an intensity $r$ and an angle $\theta$:
\begin{equation}
r = \min\left(1, \sqrt{P^2 + A^2}\right),\qquad \theta = \mathrm{atan2}(A, P).
\label{eq:polar}
\end{equation}
The intensity $r$ is not normalized, so scenes with weak characteristics yield moderate targets.

\subsection{Map $H$: Cluster Strength Calculation (Link Between the Affect of Landscapes and Music)}\label{ssec:hevner}
\begin{figure}[t]
\centering
\includegraphics[width=0.72\columnwidth]{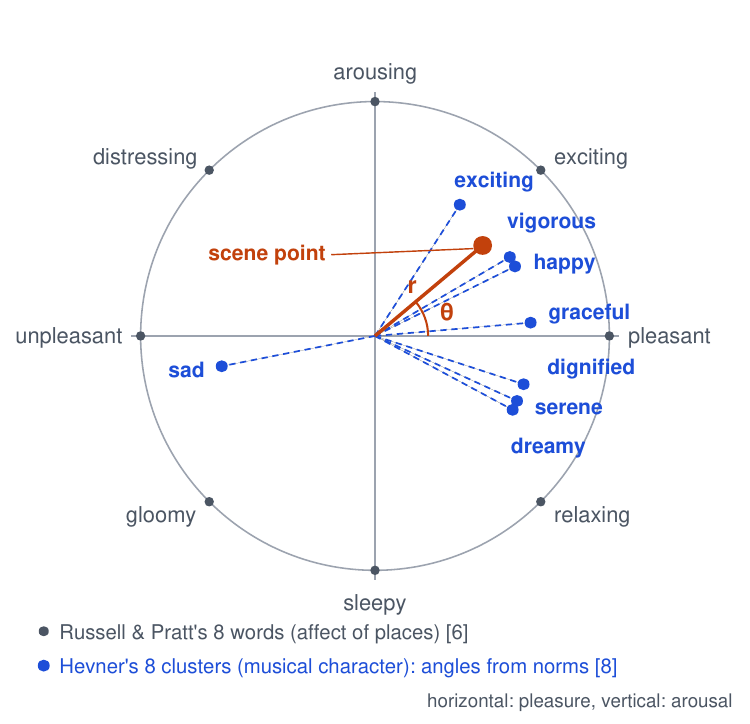}
\caption{Placement of Russell's eight words (gray) and Hevner's eight clusters (blue) on the pleasure--arousal plane. The strength of each cluster is computed by \eqref{eq:strength} from the intensity $r$ and angle $\theta$ of the scene point.}
\label{fig:plane}
\end{figure}

The map $H$ places Hevner's eight adjective clusters on the same pleasure--arousal plane, computes the strength of each cluster from its proximity to the scene point, and outputs them together with the intensity $r$ in \eqref{eq:polar}. Let $\psi_j$ be the angle of the $j$-th cluster on the plane; its strength is defined as
\begin{equation}
h_j = r \cdot \max\bigl(0, \cos(\theta - \psi_j)\bigr).
\label{eq:strength}
\end{equation}
Fig.~\ref{fig:plane} shows Russell's eight words and Hevner's eight clusters placed on the same plane. Clusters with closer angles are stronger, and clusters more than $90^\circ$ apart have zero strength. The cluster strengths are not normalized, so the scene intensity $r$ is preserved.

\subsection{Map $B$: Target Point Generation (Target Point Generator) and Map $M$: Song Selection}\label{ssec:target}
The map $B$ uses the correspondence between each cluster and the musical elements that Hevner obtained experimentally\cite{hevner1937}. Let $p_{j,e} \in [-1, 1]$ be the position of the $j$-th cluster on element $e$; the target point is defined as the average weighted by the cluster strengths:
\begin{equation}
t_e = \kappa \cdot r \cdot \frac{\sum_j h_j\, p_{j,e}}{\sum_j h_j}.
\label{eq:target}
\end{equation}
Here, $\kappa$ is a common scale factor that matches the range of the target point to the scale on the music side; since the same value is used for all elements, the ratios between elements are preserved. A song $m$ is represented by the values $\boldsymbol{v}_m$ of the same elements measured from audio, and with the distance using element weights $w_e$,
\begin{equation}
d(\boldsymbol{t}, \boldsymbol{v}) = \sqrt{\frac{\sum_e w_e\,(t_e - v_e)^2}{\sum_e w_e}},
\label{eq:distance}
\end{equation}
the map $M$ is defined as
\begin{equation}
m^* = M(\boldsymbol{t}) = \mathop{\mathrm{arg\,min}}_{m}\, d(\boldsymbol{t}, \boldsymbol{v}_m).
\label{eq:select}
\end{equation}

\section{Implementation}\label{sec:impl}
In this section, we present the implementation of Geo-Scenic Affect Coding. We describe the values actually used for each map in Section~\ref{sec:method} and how we measure the musical elements.

\subsection{Landscape Map and Weather Data}\label{ssec:map}
The landscape map covers Kanagawa Prefecture and Tokyo (excluding the islands). Using the JIS regional mesh, cells are 500\,m outside densely inhabited districts (DIDs), 125\,m inside, and 250\,m at the boundaries (144,906 cells in total). Landscapes are classified into four classes---coastal, mountain road, rural/suburban, and urban---by rules based on the distance from the coastline, inside/outside DIDs, and elevation, relief, and forest cover; naturalness, openness, and liveliness are computed from OpenStreetMap land use and elevation data. Weather codes from OpenWeatherMap (One Call API 3.0) are grouped into four classes: clear (800--802), clouds (803--804 and 7xx), rain (2xx, 3xx, 5xx), and snow (6xx). Based on sunrise and sunset times, the time of day is morning (1\,h before sunrise to 9:00), daytime (9:00 to 1\,h before sunset), evening (1\,h before to 1.5\,h after sunset), or night (otherwise); seasons are by month (spring: Mar.--May, etc.).

\subsection{Prior Model and Correction by Continuous Values}\label{ssec:prior}
The part of $F$ due to the categorical attributes is defined by the following prior model. For each axis $x \in \{P, A\}$,
\begin{equation}
\begin{aligned}
f_x(s) = \mathrm{clip}\Bigl(\, & b^T_x + g^{S\to L}_x g^{T\to L}_x b^L_x\\
& + g^{T\to WS}_x \bigl( g^{L\to W}_x b^W_x + b^S_x \bigr) \Bigr).
\end{aligned}
\label{eq:prior}
\end{equation}
Here, $b^T, b^L, b^W, b^S$ are the base values of time of day, landscape, weather, and season (Table~\ref{tab:base}), and $g$ are gains representing interactions between attributes: the effect of landscape modulated by season (summer 1.30, winter 0.60, etc.) and by time of day (night: 0.75 for pleasure, 0.55 for arousal), that of weather by landscape (urban 0.70--0.80, mountain road 1.20--1.35, etc.), and that of weather and season by time of day (night: 0.75, 0.50). The base values follow the finding that natural landscapes, especially waterscapes, are preferred over urban ones. Under the closed-world assumption, night, snow, and winter are defined as quiet (low arousal) rather than unpleasant, and the city as everyday scenery, so their pleasure is 0; rain leans unpleasant but differs from sadness ($-0.14$).

\begin{table}[t]
\caption{Base Values (Pleasure, Arousal) of the Prior Model for Each Categorical Attribute}
\label{tab:base}
\centering
\footnotesize
\setlength{\tabcolsep}{3pt}
\begin{tabular}{lll}
\hline
Landscape & coastal $(+.24, +.14)$ & mountain road $(+.16, -.04)$\\
 & rural/suburban $(+.11, -.16)$ & urban $(0, +.26)$\\
Weather & clear $(+.16, +.12)$ & clouds $(-.06, -.04)$\\
 & rain $(-.14, -.12)$ & snow $(0, -.10)$\\
Season & spring $(+.13, +.06)$ & summer $(+.10, +.18)$\\
 & autumn $(+.06, -.06)$ & winter $(0, -.10)$\\
Time & morning $(+.08, +.10)$ & daytime $(+.10, +.20)$\\
 & evening $(+.03, -.08)$ & night $(0, -.45)$\\
\hline
\end{tabular}
\end{table}

The continuous values are added as deviations $\Delta n, \Delta o, \Delta l$ (naturalness, openness, liveliness) from the mean of the same landscape class:
\begin{equation}
P = \gamma_P \bigl( f_P + \alpha_n \Delta n + \alpha_o \Delta o \bigr),\quad
A = \gamma_A \bigl( f_A + \beta_l \Delta l \bigr).
\label{eq:correct}
\end{equation}
The coefficients are set to $\alpha_n = 0.15$, $\alpha_o = 0.10$, and $\beta_l = 0.20$, so that naturalness and openness increase pleasure and liveliness increases arousal. The factors $\gamma_P = 1.141$ and $\gamma_A = 1.009$ are set so that the maxima of pleasure and arousal over all combinations of categorical attributes (224 combinations, excluding snow in summer and autumn, which does not occur in Japan) equal 1.

\subsection{Angles of Hevner's Eight Clusters}\label{ssec:angle}
The angle $\psi_j$ of each cluster is obtained using valence and arousal ratings of 13,915 English words\cite{warriner2013}. For the 58 of Hevner's 66 adjectives\cite{hevner1936} that have ratings, positions on the plane with the mean of all words (valence 5.06, arousal 4.21) as the origin are averaged within each cluster, and the direction is taken as the angle (Table~\ref{tab:hevner}). Only ``sad'' lies on the unpleasant side; ``dignified,'' ``serene,'' and ``dreamy'' lie toward pleasant and low arousal.

\subsection{Musical Elements Used and Target Point Settings}\label{ssec:elements}
The position $p_{j,e}$ of each cluster on each element is obtained from Hevner's table of weights summarizing six experiments\cite{hevner1937}, by dividing by the maximum absolute weight of each element:
\begin{equation}
p_{j,e} = \frac{c_{j,e}}{\max_{j'} |c_{j',e}|},
\label{eq:position}
\end{equation}
where $c_{j,e}$ is the weight of cluster $j$ on element $e$ (its sign indicates the direction); clusters left blank in the table are treated as having no effect and are excluded from the average. Hevner examined six elements---mode, tempo, pitch, rhythm, harmony, and melody---of which we use four: tempo, mode, pitch, and harmony. Hevner stated that melody is of no real importance in conveying meaning\cite{hevner1937}, and rhythm is excluded because its original manipulation\cite{hevner1936} is difficult to measure from recordings and its target values are almost 0 (standard deviation 0.013 over the 224 combinations). The element weight $w_e$ is the sum of the table's weights for each element divided by that of tempo, giving tempo 1.00, pitch 0.76, mode 0.73, and harmony 0.64. $\kappa = 1.97$ is set so that the 95th percentile of $\max_e |t_e|$ with $\kappa = 1$ over the 224 combinations equals 1.

\begin{table}[t]
\caption{Angles $\psi_j$ of Hevner's Eight Adjective Clusters on the Pleasure--Arousal Plane and Their Positions $p_{j,e}$ on the Four Musical Elements (---: No Effect)}
\label{tab:hevner}
\centering
\small
\setlength{\tabcolsep}{4pt}
\begin{tabular}{lrrrrr}
\hline
Cluster & $\psi_j$ & Tempo & Mode & Pitch & Harmony \\
\hline
Dignified & $342^\circ$ & $-0.67$ & $+0.17$ & $-0.53$ & $-0.19$ \\
Sad & $191^\circ$ & $-0.57$ & $-0.83$ & $-1.00$ & $+0.44$ \\
Dreamy & $332^\circ$ & $-0.76$ & $-0.50$ & $+0.32$ & $-0.25$ \\
Serene & $335^\circ$ & $-0.95$ & $+0.13$ & $+0.42$ & $-0.63$ \\
Graceful & $5^\circ$ & $+0.29$ & $+0.88$ & $+0.84$ & $-0.75$ \\
Happy & $26^\circ$ & $+0.95$ & $+1.00$ & $+0.32$ & $-1.00$ \\
Exciting & $57^\circ$ & $+1.00$ & --- & $-0.47$ & $+0.88$ \\
Vigorous & $30^\circ$ & $+0.29$ & --- & $-0.68$ & $+0.50$ \\
\hline
Positive ($+$) & & fast & major & high & complex \\
Negative ($-$) & & slow & minor & low & simple \\
\hline
\end{tabular}
\end{table}

\subsection{Song Pool and Measurement of Musical Elements}\label{ssec:pool}
As a common song pool, we use 2,728 songs from MTG-Jamendo\cite{mtgjamendo}, which are released under Creative Commons licenses, and analyze up to 60\,s of each song starting at 30\,s (30--90\,s); to avoid introductions (songs with less than 10\,s after 30\,s are analyzed from the beginning). Each element is measured by an indicator corresponding to the manipulation in Hevner's experiments. For tempo (playing speed), we use the number of note onsets per second (onset density), because tempo (BPM) estimation frequently counted slow songs at double speed. For mode (major/minor), we use the difference in correlation with the major and minor key profiles\cite{krumhansl1990}; for pitch (octave transposition), the weighted median of the energy per pitch class of the harmonic component; and for harmony (consonance/dissonance), the dissonance computed from the roughness between partials\cite{sethares1993}. Each indicator was confirmed to change as expected under the original manipulations. The music-side values are converted, based on ranks within the pool, to a scale with the median at 0 and the 5th and 95th percentiles at $\pm 1$ (only mode uses an absolute scale with major as positive).

\subsection{Examples}\label{ssec:example}
\begin{figure}[t]
\centering
\includegraphics[width=0.95\columnwidth]{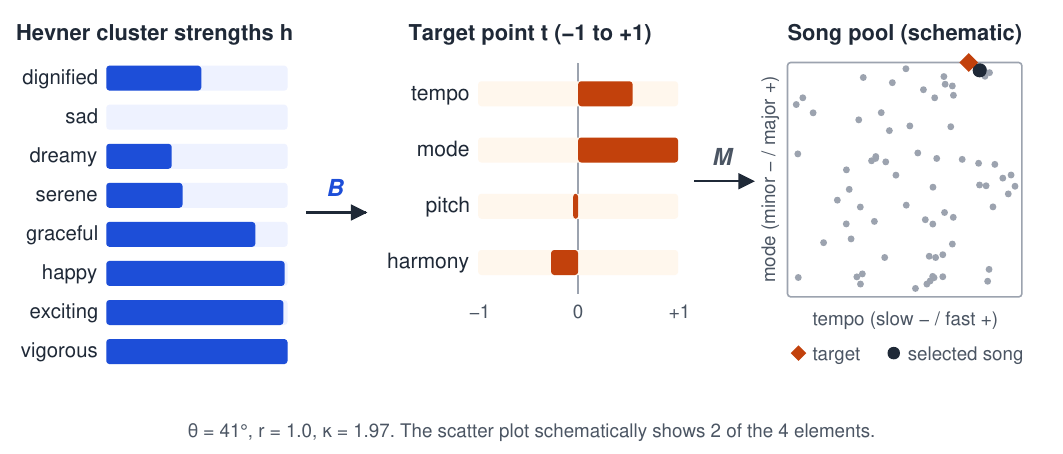}
\caption{Process details of the maps $H$ \eqref{eq:strength}, $B$ \eqref{eq:target}, and $M$ \eqref{eq:distance}, \eqref{eq:select} for a clear summer daytime scene near Enoshima.}
\label{fig:example}
\end{figure}

Table~\ref{tab:example} shows the values at each stage of recommendation for representative locations and scenes. For the clear summer daytime scene, $r$ is large, the ``vigorous'' cluster becomes strongest, and fast, major-leaning music becomes the target. In contrast, for the winter night scenes, the ``sad'' and ``dreamy'' clusters become strong, and slow, minor-leaning music becomes the target. Fig.~\ref{fig:example} shows the process from cluster strengths through the target point to song selection for a clear summer daytime scene near Enoshima. Over all 224 combinations of categorical attributes, 14 scenes have negative pleasure, and 37 distinct songs are ranked first.

\begin{table}[t]
\caption{Examples of the Values at Each Stage of Recommendation: Scene Is Season/Time/Weather; U: Urban, C: Coastal, M: Mountain Road, R: Rural/Suburban; Tempo Is Onset Density [1/s]}
\label{tab:example}
\centering
\footnotesize
\setlength{\tabcolsep}{2pt}
\begin{tabular}{llrrlrr}
\hline
Location & Scene & $r$ & $\theta$ & Strongest & Tempo & Mode \\
\hline
Enoshima (C) & sum./day/clr & 1.00 & $41^\circ$ & vigorous & 5.3 & $+1.00$ \\
Lake Ashi (M) & aut./eve./clr & 0.48 & $2^\circ$ & graceful & 3.8 & $+0.34$ \\
Shin-Yokohama (U) & win./night/rain & 0.38 & $249^\circ$ & sad & 2.7 & $-0.52$ \\
Isehara (R) & win./night/snow & 0.62 & $278^\circ$ & dreamy & 1.5 & $-0.11$ \\
\hline
\end{tabular}
\end{table}

\section{Evaluation Experiment}\label{sec:eval}

\subsection{Experimental Design}\label{ssec:design}
We conducted a web-based evaluation experiment. In each trial, the scene name and a street photograph (Mapillary) were presented, and participants listened to three songs in random order without being told the conditions, answering whether each song ``fits'' (Good) or ``does not fit'' (Bad) the scene: (1) Proposed: the song closest to the target point; (2) Random: a song randomly selected from the pool (excluding the top 10 of the proposed ranking); (3) Opposite scene: a song selected by the same procedure from the point obtained by reflecting the scene point through the origin ($\theta + 180^\circ$, same $r$). No song was presented twice to a participant; the listening segment equaled the analysis segment, and answers required at least 5\,s of playback.

Since recommendations differ mainly by landscape and day/night, eight scenes combining the four landscapes with daytime and night (autumn, clear) form the main analysis, and three scenes with evening, spring, or winter serve as references (Table~\ref{tab:scenes}). For each landscape, a representative cell (with continuous values close to the landscape's median) was used. Rain and snow scenes were excluded because their $r$ is small (0.1--0.3).

\begin{table}[t]
\caption{Scenes Used in the Evaluation: All Clear; S01--S08: Main Analysis, S09--S11: Reference; Mountain: Mountain Road, Rural: Rural/Suburban}
\label{tab:scenes}
\centering
\footnotesize
\setlength{\tabcolsep}{2.5pt}
\begin{tabular}{lllr|lllr}
\hline
ID & Landscape & Season/time & $r$ & ID & Landscape & Season/time & $r$ \\
\hline
S01 & urban & aut./day & 0.63 & S07 & mountain & aut./day & 0.71 \\
S02 & urban & aut./night & 0.34 & S08 & mountain & aut./night & 0.57 \\
S03 & coastal & aut./day & 0.88 & S09 & coastal & spr./eve. & 0.76 \\
S04 & coastal & aut./night & 0.54 & S10 & rural & spr./eve. & 0.51 \\
S05 & rural & aut./day & 0.55 & S11 & mountain & win./day & 0.54 \\
S06 & rural & aut./night & 0.59 & & & & \\
\hline
\end{tabular}
\end{table}

Participants were instructed to answer based on whether the song fits the scene, not on whether they like it, and answered the 11 scenes in a randomized order. Finally, they answered three songs recommended from their current location and time; this in-situ trial is treated separately.

In the analysis, we compute the proportion of Good responses for each condition and compare conditions using a mixed-effects logistic regression (lme4 in R) with condition (reference: opposite scene) and presentation order as fixed effects and participant, scene, and song as random effects; the effect of condition is tested by a likelihood-ratio test. Song is included because the same song is presented repeatedly for the same scene. The 95\% CIs of the fixed effects are obtained by a parametric bootstrap (10,000 replicates, percentile method). Within-trial differences are compared by sign tests with Holm correction.

\subsection{Results}\label{ssec:results}
Twelve participants (four aged 18--19, six in their 20s, and two in their 40s) took part in October 2026; one stopped after two scenes, and all completed trials were analyzed (123 trials, 369 responses). The in-situ trial was excluded because only two responses were obtained.

Table~\ref{tab:results} shows the proportion of Good responses by condition and the results of the mixed-effects logistic regression for the eight main scenes (89 trials, 267 responses). Adding song as a random effect significantly improved model fit ($\chi^2(1) = 10.54$, $p = 0.001$). The effect of condition was significant ($\chi^2(2) = 7.82$, $p = 0.020$), and the proposed condition received more Good responses than the opposite-scene condition (OR 4.57, $p = 0.005$). Within trials, only the proposed song was rated Good in 40 trials and only the opposite-scene song in 12 ($p < 0.001$). In contrast, the difference between the proposed and random conditions was not significant (OR 1.74, $p = 0.23$; within trials, 29 vs.\ 20, $p = 0.25$).

Pooling all conditions, the closer a song was to the target point (distance \eqref{eq:distance}), the higher the proportion of Good responses (62\% at distances of 0.3 or less and 34\% above 0.9; OR 0.32 per unit distance, 95\% CI 0.11--0.92, $p = 0.034$).

The proportions (proposed, random, opposite) were 57\%, 52\%, and 32\% in the daytime scenes and 64\%, 49\%, and 27\% in the night scenes, with no significant condition $\times$ day/night interaction ($\chi^2(2) = 0.57$, $p = 0.75$). By landscape, only for urban scenes did the proposed condition (41\%) not exceed the opposite-scene condition (45\%). In the three reference scenes, the order was reversed (proposed 44\%, random 47\%, opposite 53\%), with the proposed condition at 22\% (5/23) in the two spring evening scenes; however, the interaction between condition and scene group (main vs.\ reference) was not significant ($\chi^2(2) = 3.51$, $p = 0.17$).

The standard deviation of the song random effect (logit) was 0.89, whereas the participant and scene variances were estimated at 0 (a singular fit), but the bootstrap CIs nearly matched the Wald CIs and were stable for 1,000--10,000 replicates. The proportion of Good responses varied greatly among songs (SD 0.28 across the 23 songs presented four or more times), and only 13 distinct proposed songs were used. The median playback time was 7.5\,s.

\begin{table}[t]
\caption{Good Rates and Mixed-Effects Logistic Regression: Main S01--S08, Ref.\ S09--S11; Order-Adjusted ORs vs.\ Opposite (Main) with Bootstrap 95\% CIs and Wald $p$ (Proposed vs.\ Random: OR 1.74 [0.71, 4.33], $p = .23$)}
\label{tab:results}
\centering
\footnotesize
\setlength{\tabcolsep}{3pt}
\begin{tabular}{lllll}
\hline
Condition & Good (main) & Good (ref.) & OR [95\% CI] & $p$ \\
\hline
Proposed & 61\% (54/89) & 44\% (15/34) & 4.57 [1.62, 13.8] & .005 \\
Random & 51\% (45/89) & 47\% (16/34) & 2.63 [1.10, 6.56] & .034 \\
Opposite & 29\% (26/89) & 53\% (18/34) & reference & --- \\
\hline
\end{tabular}
\end{table}

\section{Discussion}\label{sec:discussion}

\subsection{Discussion of the Results}\label{ssec:disc-results}
Since the opposite-scene condition reverses only the angle while keeping $r$, its clear difference from the proposed condition, supported by the distance effect pooled over conditions, suggests that the direction on the pleasure--arousal plane estimated from location and time corresponds to human judgments. This comparison shows that the estimated direction is discriminative; however, superiority over random or context-based baselines has not been established. This held for day and night and across landscapes except urban (S02 had the smallest $r = 0.34$).

The proposed and random conditions did not differ significantly. A likely explanation, to be tested in future work, is that the variation among songs (the largest random effect; only 13 proposed songs) exceeded the condition differences. Given the short playback time (median 7.5\,s), participants may have judged songs by impressions not captured by the four elements, such as timbre and genre. An exploratory analysis of the random songs also found no relation for tempo, which has the largest weight, suggesting that its weight may be too large.

The reversal in the reference scenes was not significant, but since S09 (spring evening) and S07 (autumn daytime) lie in almost the same direction, the prior model may not fully capture the evening atmosphere.

\subsection{Significance of Linking the Affect of Landscapes and Music}\label{ssec:significance}
This study treats the affective spaces of landscapes and music as distinct and defines the translation people perform unconsciously between them as maps via the pleasure--arousal plane. Because established vocabularies of each field\cite{russell1980,hevner1936} are placed on the same plane with word rating data\cite{warriner2013}, the translation is determined reproducibly without training data or manual tags. The experiment showed that this translation is consistent with human perception. Because the translation is divided into stages, a recommendation can be explained from landscape words through musical clusters to element values, and the stage to be improved can be identified; our results suggest, as a hypothesis, that it is mainly the music-side representation. This framework provides a foundation for maps that carry the atmosphere of scenes.

\subsection{Limitations and Future Work}\label{ssec:limitations}
The limitations of this study are the small number of participants (12, mostly in their teens and 20s), songs almost fixed for each scene, short playback times, the confounding of season and time of day in the reference scenes, evaluation with clear weather only, evaluation with still images rather than actual travel, and participant and scene variances that were not estimable at this scale. In future work, we will increase participants and songs, examine the stability of the variance estimates (e.g., Bayesian estimation with weak priors), present multiple songs close to the target point, revise the element weights, add features such as timbre and genre, and evaluate rainy and snowy scenes and scenes during actual travel.

\subsection{Conclusion}\label{ssec:conclusion}
We proposed Geo-Scenic Affect Coding, which estimates the atmosphere of a scene from location and time alone and links it to music via Hevner's adjective clusters on the pleasure--arousal plane. With 12 participants, proposed songs were judged to fit significantly more often than those from the reversed direction (61\% vs.\ 29\%), whereas the difference from random selection was not significant. These results indicate that the method captures the direction of the atmosphere of a scene, while song selection leaves room for improvement.

\section*{Acknowledgment}
A generative AI (a large language model) was used to assist with English writing and editing. All research design, implementation, analysis, and conclusions are the authors' own.


\begin{thebibliography}{00}
\bibitem{greb2019} F. Greb, J. Steffens, and W. Schlotz, ``Modeling music-selection behavior in everyday life: A multilevel statistical learning approach and mediation analysis of experience sampling data,'' \textit{Frontiers in Psychology}, vol. 10, 390, 2019.
\bibitem{zhao2020} S. Zhao, Y. Li, X. Yao, W. Nie, P. Xu, J. Yang, and K. Keutzer, ``Emotion-based end-to-end matching between image and music in valence-arousal space,'' in \textit{Proc. ACM Int. Conf. Multimedia}, 2020.
\bibitem{hmr2026} R. Hayashi, Y. Takahashi, and A. Uraki, ``Harmonious Music Recommendation: A drive-scene music recommendation method integrating dynamic spatial context and user preference,'' \textit{IPSJ SIG Technical Report}, vol. 2026-DBS-183, no. 1, pp. 1--7, Sep. 2026 (in Japanese).
\bibitem{dubey2016} A. Dubey, N. Naik, D. Parikh, R. Raskar, and C. A. Hidalgo, ``Deep learning the city: Quantifying urban perception at a global scale,'' in \textit{Proc. ECCV}, 2016.
\bibitem{ching2025} J. Ching and G. Widmer, ``A study on the data distribution gap in music emotion recognition,'' in \textit{Proc. CMMR}, 2025.
\bibitem{russell1980} J. A. Russell and G. Pratt, ``A description of the affective quality attributed to environments,'' \textit{J. Personality and Social Psychology}, vol. 38, no. 2, pp. 311--322, 1980.
\bibitem{hevner1936} K. Hevner, ``Experimental studies of the elements of expression in music,'' \textit{American J. Psychology}, vol. 48, no. 2, pp. 246--268, 1936.
\bibitem{warriner2013} A. B. Warriner, V. Kuperman, and M. Brysbaert, ``Norms of valence, arousal, and dominance for 13,915 English lemmas,'' \textit{Behavior Research Methods}, vol. 45, pp. 1191--1207, 2013.
\bibitem{braunhofer2013} M. Braunhofer, M. Kaminskas, and F. Ricci, ``Location-aware music recommendation,'' \textit{Int. J. Multimedia Information Retrieval}, vol. 2, no. 1, pp. 31--44, 2013.
\bibitem{situnes2024} V. Grigorev, J. Li, W. Ma, \textit{et al.}, ``SiTunes: A situational music recommendation dataset with physiological and psychological signals,'' in \textit{Proc. ACM SIGIR Conf. Human Information Interaction and Retrieval (CHIIR)}, 2024.
\bibitem{harada2025} K. Harada and T. Oki, ``How do weather and time of day affect street impression?,'' \textit{ISPRS Annals of the Photogrammetry, Remote Sensing and Spatial Information Sciences}, vol. X-4/W7-2025, pp. 43--50, 2025.
\bibitem{ijichi2005} A. Ijichi and Y. Kiyoki, ``A Kansei metadata generation method for music data dealing with dramatic interpretation,'' in \textit{Information Modelling and Knowledge Bases XVI}. IOS Press, 2005, pp. 170--182.
\bibitem{uraki2026} A. Uraki and Y. Kiyoki, ``Time-axis granularity synthesizer on semantic data scope,'' in \textit{Proc. 36th Int. Conf. Information Modelling and Knowledge Bases (EJC2026)}, Vaasa, Finland, Jun. 2026, to appear in \textit{Information Modelling and Knowledge Bases XXXVIII}, IOS Press.
\bibitem{hevner1937} K. Hevner, ``The affective value of pitch and tempo in music,'' \textit{American J. Psychology}, vol. 49, no. 4, pp. 621--630, 1937.
\bibitem{mtgjamendo} D. Bogdanov, M. Won, P. Tovstogan, A. Porter, and X. Serra, ``The MTG-Jamendo dataset for automatic music tagging,'' in \textit{Proc. ICML Workshop on Machine Learning for Music Discovery}, 2019.
\bibitem{krumhansl1990} C. L. Krumhansl, \textit{Cognitive Foundations of Musical Pitch}. New York: Oxford University Press, 1990.
\bibitem{sethares1993} W. A. Sethares, ``Local consonance and the relationship between timbre and scale,'' \textit{J. Acoustical Society of America}, vol. 94, no. 3, pp. 1218--1228, 1993.
\end{thebibliography}
\end{document}